# A symmetry-based derivation of the drift-flux momentum equation of two-phase flow with inertial coupling

Alejandro Clausse[1,2,*]

[1]Instituto Tecnológico de Buenos Aires, Iguazú 34, 1437 Buenos Aires, Argentina.
[2] School of Nuclear Engineering, Purdue University, West Lafayette, IN 47907, USA.
[*]Email clausse@exa.unicen.edu.ar, ORCID 0000-0003-3547-6597

## Abstract

The drift-flux model of two-phase flow is formulated as a nonholonomic kinematic constraint within the Lagrangian description of the mixture. Because uniform translations of both phases constitute a symmetry of the constrained Lagrangian, the nonholonomic version of Noether’s theorem directly yields the mixture momentum equation as the associated conserved current, without requiring the separate derivation and subsequent combination of the phase momentum equations. Relative to the classical mixture model, the only additional physical ingredient is the kinetic energy stored in fluctuations generated by the relative phase motion, including wakes, recirculation patterns, and added-mass effects. An inertial-coupling stress then emerges naturally from this energy, in the same way that pressure arises from internal energy in continuum mechanics. The multiplier that enforces the confinement condition is shown to differ from the wall pressure by a term that arises from the same fluctuations. When the equation is written in terms of the wall pressure, the inertial-coupling stress becomes the difference between the momentum fluxes of the streamwise and the transverse velocity fluctuations, which is positive when the former prevail. Noether’s theorem also clarifies the absence of a conservation law for the relative motion itself when the drift-flux closure is imposed, since relative translations are not symmetries because they violate the drift-flux constraint. Consequently, the relative momentum is balanced by the corresponding constraint reaction, which provides a local criterion for assessing the validity of the quasi-equilibrium assumption. For dilute bubbly flows, the inertial-coupling stress is shown to exceed the classical drift stress by a factor proportional to the liquid-to-gas density ratio. The framework is further extended to evaporating flows, accounting for momentum transfer associated with the velocity discontinuity of the exchanged mass and identifying the admissible distributions of the resulting interfacial force between phases.

## 1. Introduction

The drift-flux model is still the workhorse of one-dimensional two-phase flow analysis for many applications (Ishii, 1975; Ishii and Hibiki, 2011). Its central assumption is that the relative motion between phases relaxes quickly to a quasi-equilibrium state in which interfacial drag balances buoyancy, so that the drift flux can be represented by an algebraic closure in terms of the volume fraction and, eventually, the total volumetric flux. The flow is then described by the mixture continuity and momentum equations plus a kinematic equation for the volume fraction. The success of the model rests on the fact that, in most engineering conduits, the relaxation of the relative motion is much faster than the transit time of the mixture.

The drift-flux model is usually regarded as a reduced form of the two-fluid model, obtained by replacing the momentum equations of the individual phases with a single mixture momentum equation and an algebraic closure for the relative motion. The two-fluid model, however, is notoriously ill-posed when both fluids share a single pressure field, a problem that, despite extensive efforts, still needs more attention and investigation (Lhuillier et al., 2013; López de Bertodano et al., 2017). Since the early work on interfacial pressure forces (Stuhmiller, 1977), it has been recognized that a physically sound remedy lies in the inertial interactions between the phases. When one fluid moves relative to the other, it sets in motion a portion of the surrounding fluid, generating wakes and recirculation that store kinetic energy, as in the added mass of immersed bodies. Wallis (1990) explored a variety of inertial-coupling models of this kind, and Pauchon and Smereka (1992) compared the averaging and the variational descriptions of momentum interactions in dispersed flow, obtaining a compact criterion for the inertial-coupling functions that renders the equations hyperbolic.

The variational formulation is particularly well suited to this problem, because the inertial coupling enters as a term of the kinetic energy, and the corresponding forces and stresses follow without further modeling. Geurst (1986) applied Hamilton’s principle to bubbly liquid/gas mixtures, and Gouin (1990) developed a general variational theory of mixtures in which each constituent is described in its own reference space, avoiding the interaction terms that were difficult to interpret in earlier mixture theories. Giovine and Oliveri (1993) derived the balance equations of compressible immiscible mixtures of two perfect fluids from a variational principle and, assuming that both phases share the same motion, obtained a generalized Korteweg–de Vries equation for the mixture waves. Gavrilyuk and Perepechko (1998) and Gavrilyuk et al. (1998) showed that hyperbolic models of two-velocity media are obtained when the energy depends on the relative velocity between phases, and Gavrilyuk and Gouin (1999) cast the governing equations arising from Hamilton’s principle in a conservative form that makes the momentum fluxes explicit. The same framework provides the conditions at contact interfaces and shows that bubbles can stabilize the Kelvin–Helmholtz instability over certain ranges of wavelengths (Gavrilyuk et al., 2004), while the dissipative counterpart of the inertial interactions, such as the drag on a bubble within a cloud of bubbles, can be computed consistently with the same microscopic picture (Gavrilyuk and Teshukov, 2005). More recently, geometric variational methods have been applied to porous media saturated with incompressible fluids, where kinetic energies of solid and fluid are coupled through an incompressibility constraint (Farkhutdinov et al., 2020). Comprehensive accounts of the variational formulation in mechanics, including the principle of virtual power for dissipative forces, can be found in Taroco et al. (2020).

A useful device in the variational formulation of fluid dynamics is the representation of velocities by means of Clebsch potentials, which enforce the continuity equations through Lagrange multipliers (Seliger and Whitham, 1968; Casetta and Pesce, 2011). In a previous work, Clausse and López de Bertodano (2021) used this representation to formulate the two-fluid model with the superficial velocity and the drift flux as state variables, which describe the two natural motion modes of the two-fluid system: the motion of the center of mass of the mixture and the relative motion between fluids. A key result was that the kinetic energy stored in the velocity fluctuations induced by the interaction between fluids introduces an additional stress in the mixture momentum equation. This term vanishes in Ishii’s classical drift-flux formulation, and it may have measurable consequences on the pressure drop of two-phase flows. The same variational two-fluid model was later shown to reproduce kinematically stable slug-flow structures (Clausse et al., 2022).

Previous derivations of the drift-flux mixture momentum equation required Clebsch potentials, a gauge transformation and the elimination of the potentials between the Euler–Lagrange equations of both motion modes (Clausse and López de Bertodano, 2021). Although rigorous, that route is long, and it obscures the simple physical origin of the inertial-coupling stress, which remains unfamiliar to a large part of the two-phase flow community. The purpose of this paper is to present a short derivation of the drift-flux mixture momentum equation that requires only Hamilton’s principle and the analysis of the symmetry of the kinetic energy of the mixture.

Noether’s theorem (Noether, 1918) states that every continuous symmetry of the action of a mechanical system corresponds to a conserved quantity. In continuum mechanics, the conserved quantity obeys a local transport equation, in which the rate of change of a density is balanced by the divergence of a flux. Invariance under time translations yields the energy equation, invariance under spatial translations yields the momentum equation, and invariance under Galilean boosts yields the motion of the center of mass. The theorem thus provides the momentum flux directly from the Lagrangian, without the need to derive and combine the equations of motion of the individual constituents. In this paper, Noether’s theorem is applied to the Lagrangian of a two-phase mixture subject to the drift-flux closure in order to derive the mixture momentum equation with inertial coupling.

The key observation is that, in the drift-flux model, the relative motion is not a free degree of freedom, but it is fixed by the algebraic closure. Since the closure links a velocity (the drift flux) with a configuration variable (the volume fraction), it is a nonholonomic constraint (Bloch, 2003), and the appropriate variational treatment is the d’Alembert’s principle, so the reaction of the constraint does no work on the admissible virtual displacements. These are the displacements that move both phases together. Since a uniform translation of both phases is a symmetry of the Lagrangian and is compatible with the constraint, the nonholonomic version of Noether’s theorem (Arnold et al., 1988; Bloch et al., 1996) delivers the mixture momentum equation directly as the conserved current associated with that symmetry, and the only remaining task is to evaluate the current for the kinetic energy of the mixture. In this way, the assumption of a common motion of both phases, introduced as a simplifying hypothesis by Giovine and Oliveri (1993), acquires a precise meaning: it is the variational counterpart of the drift-flux closure, and the reaction of the constraint measures the departure from quasi-equilibrium.

The formulation also clarifies the treatment of phase change. When mass is transferred between phases, the newly created fluid must acquire the momentum of the phase that receives it, including the added-mass momentum of the surrounding fluid. This is a problem of the mechanics of variable-mass systems, which has recently been revisited in connection with the added-mass concept (Franceschini et al., 2025). In the present context, it leads to an interfacial momentum exchange based on the conjugate velocities of the phases, whose distribution between phases is restricted by the second law.

The paper is organized as follows. Section 2 introduces the kinetic energy of the mixture and discusses the drift-flux closure as a nonholonomic constraint. Section 3 applies Noether’s theorem to obtain the mixture momentum equation, relates the multiplier of the confinement condition to the wall pressure, and analyzes the reaction of the constraint and the validity of the quasi-equilibrium assumption. Section 4 extends the formulation to evaporating flows, and Section 5 summarizes the conclusions.

## 2. The drift flux role in the kinetic energy of a two-phase mixture

Let us consider one-dimensional flow of two incompressible fluids in a conduit of constant cross section. Following the usual convention, $i = 1,2$, denotes the denser and lighter fluid, respectively. The volume fractions, $\alpha_i$, the mean velocities, $u_i$, and the densities, $\rho_i$, define the mixture density, $\rho_m$, the superficial velocity, $j$, the mixture momentum, $\rho_m v_m$, and the drift flux, $J$:

$$\rho_m = \sum_i \alpha_i \, \rho_i \tag{1}$$

$$j = \sum_i \alpha_i \, u_i \tag{2}$$

$$\rho_m v_m = \sum_i \rho_i \, \alpha_i u_i \tag{3}$$

$$J = \alpha_1 \alpha_2 u_r \tag{4}$$

$$u_r = u_2 - u_1 \tag{5}$$

Mass conservation of each fluid and the confinement condition read

$$\frac{\partial \alpha_i}{\partial t} + \frac{\partial \alpha_i u_i}{\partial x} = 0 \tag{6}$$

$$\alpha_1 + \alpha_2 = 1 \tag{7}$$

which together imply $\partial j / \partial x = 0$.

The kinetic energy density of the mixture consists of the energy of the mean motion of each fluid plus the energy of the velocity fluctuations induced by the relative motion between fluids (Clausse and López de Bertodano, 2021),

$$K = \frac{1}{2} \sum_i \rho_i \, \alpha_i u_i^2 + \frac{1}{2} \sum_i \rho_i \, \alpha_i \gamma_i(\alpha_i) J^2 \tag{8}$$

where the inertial-coupling functions are defined as:

$$\gamma_i = \frac{\sigma_i^2}{J^2} \tag{9}$$

and $\sigma_i^2$ is the velocity variance in each fluid. They generate the virtual mass and interfacial pressure terms, and must be provided by constitutive modeling of the flow topology. The second sum in Eq. (8) is the only physical ingredient that is new with respect to the classical mixture model. Since it depends on the velocities only through the relative velocity, it is Galilean invariant.

For the variational derivation it is convenient to regard $K$ as a function of the four variables $\alpha_1$, $\alpha_2$, $u_1$, $u_2$ with the confinement condition imposed by a Lagrange multiplier. To this end, the drift flux will be written as

$$J = \frac{\alpha_1 \alpha_2}{\alpha_1 + \alpha_2} \, (u_2 - u_1) \tag{10}$$

which coincides with Eq. (4) when Eq. (7) is satisfied. This form corresponds exactly to the representation $u_i = j + (-1)^i J / \alpha_i$ used in the Clebsch formulation (which associates the velocity with potentials), and it guarantees that the multiplier introduced below is the same field that is called pressure in Clausse and López de Bertodano (2021).

Note two important properties of Eq. (10), which will be used later: $J$ is homogeneous of degree one in the velocities and in the volume fractions, and

$$\frac{\partial J}{\partial u_1} + \frac{\partial J}{\partial u_2} = 0 \tag{11}$$

In the drift-flux model the relative motion is given by an algebraic closure,

$$J = J(\alpha_2) \tag{12}$$

This simplification is equivalent to a quasi-equilibrium relation obtained by balancing interfacial drag and buoyancy (Clausse and López de Bertodano, 2021). A dependence of $J$ on $j$, as in the Zuber–Findlay correlation, is discussed in Section 3.5.

Equation (12) relates a velocity-like variable, $J$, to a configuration variable, $\alpha_2$. Constraints of this kind are called nonholonomic (Bloch, 2003). There are two inequivalent ways of introducing them in a variational principle. In the vakonomic approach, the constraint is substituted into the action before varying. In the nonholonomic approach, which is the one consistent with Newtonian mechanics, the constraint is imposed through d’Alembert’s principle. In the latter, the reaction force does no work on the admissible virtual displacements, which are those satisfying the constraint linearized in the velocities (Chetaev’s rule). For Eq. (12), the linearized constraint is $\delta J = 0$ at fixed configuration, that is, the admissible virtual displacements produce no relative displacement between the phases. Both phases must then be displaced by the same field, and the reaction of the constraint acts only on the relative motion. Physically, the reaction is the small deviation of the interfacial drag from the value that strictly balances buoyancy, which keeps the relative motion on the closure curve. This interpretation is developed in Section 3.4.

## 3. The mixture momentum equation

The Lagrangian density of the mixture is

$$\mathcal{L} = K(\alpha_1, \alpha_2, u_1, u_2) - \Phi\,(\alpha_1 + \alpha_2 - 1) \tag{13}$$

where the multiplier $\Phi$ enforces the confinement condition. Instead of deriving the Euler-Lagrange equations and combining them, the mixture momentum equation can be obtained directly from the symmetries of the system. In holonomic systems (which restrict the allowed configurations), Noether’s theorem associates a conservation law with each continuous symmetry of the Lagrangian. The confinement condition is a holonomic constraint, since it restricts the configuration variables $\alpha_i$ directly; it can therefore be imposed by a Lagrange multiplier, $\Phi$, which is the reaction to the incompressibility of the mixture. The continuity equations, Eq. (6), are also holonomic constraints in the Lagrangian description of the flow; rather than imposing them with multipliers, as in Clausse and López de Bertodano (2021), they are built into the variations of the fields, as shown in Appendix A. The drift-flux closure, Eq. (12), is of a different nature, because it relates the relative velocity to the configuration and cannot be integrated into a configuration constraint, so it is nonholonomic. In nonholonomic systems (which restrict the allowed motions between configurations) Noether’s theorem still holds but in a restricted form (Arnold et al., 1988; Bloch et al., 1996; Bloch, 2003): a one-parameter group of transformations yields a conserved momentum if (i) both the Lagrangian and the constraints are invariant under the group, and (ii) the infinitesimal generator of the group is an admissible virtual displacement. If condition (ii) fails, the corresponding momentum is not conserved but obeys a balance equation whose source is the reaction of the constraints.

Consider the uniform spatial translation of both phases, $x \rightarrow x + \varepsilon$, which induces the Eulerian variations

$$\delta u_i = -\varepsilon \frac{\partial u_i}{\partial x}, \qquad \delta \alpha_i = -\varepsilon \frac{\partial \alpha_i}{\partial x}, \qquad \delta \mathcal{L} = -\varepsilon \frac{\partial \mathcal{L}}{\partial x}. \tag{14}$$

Both conditions of the Noether’s theorem are satisfied. First, $\mathcal{L}$ does not depend explicitly on $x$, so that its variation is a divergence and the translation is a variational symmetry. The drift-flux closure, Eq. (12), is likewise invariant. Second, the translation displaces both phases by the same amount and produces no relative displacement, so that its generator satisfies the linearized constraint $\delta J = 0$ and is admissible. Since the velocities are Eulerian fields whose variations are induced by displacements of the fluid particles, the conserved current is given by the Euler–Poincaré form of Noether’s theorem (Holm et al., 1998). It reads

$$\frac{\partial P}{\partial t} + \frac{\partial \Pi}{\partial x} = 0 \tag{15}$$

$$P = \sum_i \frac{\partial \mathcal{L}}{\partial u_i} \tag{16}$$

$$\Pi = \sum_i u_i \frac{\partial \mathcal{L}}{\partial u_i} + \mathcal{L} - \sum_i \alpha_i \frac{\partial \mathcal{L}}{\partial \alpha_i} \tag{17}$$

which is the classical expression of the momentum current of multifluid Lagrangians (Geurst, 1986; Gouin, 1990; Gavrilyuk and Gouin, 1999). A proof of Eqs. (15)–(17) is given in Appendix B.

As a check, for a single compressible fluid with $\mathcal{L} = 1/2\, \rho u^2 - e(\rho)$, where $e$ is the internal energy, Eqs. (16)–(17) give $P = \rho u$ and $\Pi = \rho u^2 + \rho e' - e = \rho u^2 + p$, as expected. The pressure thus appears as the part of the stress generated by the dependence of the energy on the volume fractions. The inertial-coupling stress originates in exactly the same way.

Let us denote by $\pi_i = \partial \mathcal{L} / \partial u_i$ the momentum density conjugate to the velocity of fluid $i$, so that the mixture momentum density in Eq. (16) is $P = \sum_i \pi_i$. From Eqs. (8) and (11), the fluctuation energy contributes equal and opposite amounts to $\pi_1$ and $\pi_2$,

$$\pi_i = \rho_i \alpha_i u_i + (-1)^i \left( \frac{\alpha_1 \alpha_2}{\alpha_1 + \alpha_2} \right) GJ \tag{18}$$

where

$$G = \sum_i \rho_i\, \alpha_i \gamma_i \tag{19}$$

Therefore, the mixture momentum density is unaffected by the inertial coupling (see Appendix C), that is

$$P = \sum_i \rho_i \, \alpha_i u_i = \rho_m v_m \tag{20}$$

On the other hand, since $J$ is homogeneous of degree one in the velocities,

$$\sum_i u_i \, \pi_i = \sum_i \rho_i \alpha_i \, u_i^2 + GJ^2 \tag{21}$$

Also, since $J$ is also homogeneous of degree one in the volume fractions,

$$J = \sum_i \alpha_i \frac{\partial J}{\partial \alpha_i} \tag{22}$$

and

$$\mathcal{L} - \sum_i \alpha_i \frac{\partial \mathcal{L}}{\partial \alpha_i} = -GJ^2 - \frac{1}{2} J^2 \sum_i \rho_i \, \alpha_i^2 \frac{d\gamma_i}{d\alpha_i} + \Phi \tag{23}$$

The terms $GJ^2$ cancel in $\Pi$, and the stress becomes

$$\Pi = \sum_i \rho_i \, \alpha_i u_i^2 + \frac{1}{2} J^2 \sum_i \rho_i \frac{d\gamma_i}{d(1/\alpha_i)} + \Phi \tag{24}$$

where $d\gamma_i/d(1/\alpha_i) = -\alpha_i^2 \, d\gamma_i/d\alpha_i$.

Writing the velocities of the fluids in terms of the center-of-mass velocity,

$$u_1 = v_m - \frac{\rho_2 \alpha_2}{\rho_m} u_r \tag{25}$$

$$u_2 = v_m + \frac{\rho_1 \alpha_1}{\rho_m} u_r \tag{26}$$

the cross terms cancel and

$$\sum_i \rho_i \, \alpha_i u_i^2 = \rho_m v_m^2 + \frac{\rho_1 \rho_2 \, \alpha_1 \alpha_2 \, (\rho_1 \alpha_1 + \rho_2 \alpha_2)}{\rho_m^2} u_r^2 = \rho_m v_m^2 + \frac{\rho_1 \rho_2}{\alpha_1 \alpha_2 \rho_m} J^2 \tag{27}$$

Finally, the mixture momentum equation reads

$$\frac{\partial \rho_m v_m}{\partial t} + \frac{\partial}{\partial x} \left[ \rho_m v_m^2 + \frac{\rho_1 \rho_2}{\alpha_1 \alpha_2 \rho_m} J^2 + \frac{1}{2} J^2 \sum_i \rho_i \frac{d\gamma_i}{d(1/\alpha_i)} + \Phi \right] = 0 \tag{28}$$

with $J = J(\alpha_2)$. The first term in the bracket is the momentum flux of the center of mass of the mixture, the second is the drift stress (Ishii, 1975), and the third is the inertial-coupling stress. The relation between the multiplier $\Phi$ and the wall pressure is derived in Section 3.1. If $\gamma_i = 0$, Ishii’s drift-flux mixture momentum equation is recovered.

### *3.1 Relation between the multiplier and the wall pressure*

The stress in Eq. (28) contains the multiplier $\Phi$, which enforces the confinement condition. In a homogeneous incompressible fluid this multiplier is the pressure. In the mixture, however, it also takes up part of the stress originated by the velocity fluctuations. Therefore, $\Phi$ is not, in general, the pressure measured at the wall. The relation between them follows from the momentum balance of the mixture. The streamwise momentum crossing a section per unit area and time is the average of the density times the square of the actual velocity, so that, in the absence of external forces, the balance reads

$$\frac{\partial \rho_m v_m}{\partial t} + \frac{\partial}{\partial x} \left[ \sum_i \rho_i \alpha_i \langle u_i^2 \rangle + p \right] = 0 \tag{29}$$

where $p$ is the physical pressure averaged over the cross-section, and the angle brackets denote the average over the volume occupied by each fluid. If the fluctuations are mainly streamwise, Eq. (9) gives $\langle u_i^2 \rangle = u_i^2 + \sigma_i^2 = u_i^2 + \gamma_i J^2$. Hence, using Eqs. (19) and (27), the momentum flux is

$$\sum_i \rho_i \alpha_i \langle u_i^2 \rangle = \rho_m v_m^2 + \frac{\rho_1 \rho_2}{\alpha_1 \alpha_2 \rho_m} J^2 + G J^2 \tag{30}$$

Equations (28) and (29) describe the same balance. Hence, their stresses can differ only by a function of time, which is zero if $\Phi$ and $p$ are taken as equal where $J = 0$. The external forces, introduced in Section 3.3, are the same in both equations and do not modify this result. Equating the stresses gives

$$\Phi = p + \frac{1}{2} J^2 \sum_i \rho_i \frac{d(\alpha_i^2 \gamma_i)}{d\alpha_i} \tag{31}$$

Substituting Eq. (31) into Eq. (28), the mixture momentum equation in terms of the physical pressure is

$$\frac{\partial \rho_m v_m}{\partial t} + \frac{\partial}{\partial x} \left[ \rho_m v_m^2 + \frac{\rho_1 \rho_2}{\alpha_1 \alpha_2 \rho_m} J^2 + J^2 \sum_i \rho_i \alpha_i \gamma_i + p \right] = 0 \tag{32}$$

The inertial-coupling stress is now $GJ^2$, which is twice the energy density of the fluctuations, that is, their momentum flux. It is positive, whereas the coupling stress of Eq. (28) can have either sign, as shown in Section 3.2. Both equations are equivalent, but only $p$ can be compared with a pressure measurement. If $\gamma_i = 0$, $\Phi = p$ and only the drift stress remains.

The value of $\Phi$ depends on the definition of $J$ outside $\alpha_1 + \alpha_2 = 1$, Eq. (10). If $J = \alpha_1 \alpha_2 (u_2 - u_1)$ were used instead, the multiplier would change by $GJ^2$ and the terms in $J^2$ would change by the opposite amount. Equations (29) and (30), and therefore Eq. (32), do not depend on this choice.

Equations (30) to (32) assume that the fluctuations are mainly streamwise, as in recirculations elongated along the conduit. In that case the pressure is uniform over the cross-section and $p$ is the pressure measured at the wall. In general, $\gamma_i = \gamma_i^x + 2\gamma_i^y$, where $\gamma_i^x$ and $\gamma_i^y$ are the contributions of the streamwise and of each transverse component of the velocity to the variance, the latter assumed equal. The kinetic energy contains the complete function $\gamma_i$, so that Eq. (28) does not change, whereas only $\gamma_i^x$ enters Eq. (30). In turn, the transverse momentum balance relates the wall pressure, $p_w$, to the average pressure, $p_w = p + J^2 \sum_i \rho_i \alpha_i \gamma_i^y$, because the transverse velocity vanishes at the wall. The mixture momentum equation in terms of the wall pressure is then

$$\frac{\partial \rho_m v_m}{\partial t} + \frac{\partial}{\partial x}\left[\rho_m v_m^2 + \frac{\rho_1 \rho_2}{\alpha_1 \alpha_2 \rho_m} J^2 + J^2 \sum_i \rho_i \alpha_i \left(\gamma_i^x - \gamma_i^y\right) + p_w\right] = 0 \tag{33}$$

and the multiplier is

$$\Phi = p_w + J^2 \sum_i \rho_i \alpha_i \left(\gamma_i^x - \gamma_i^y\right) + \frac{1}{2} J^2 \sum_i \rho_i \alpha_i^2 \frac{d\gamma_i}{d\alpha_i} \tag{34}$$

For $\gamma_i^y = 0$, Eqs. (33) and (34) reduce to Eqs. (32) and (31). The inertial-coupling stress referred to the wall pressure is positive if the streamwise fluctuations prevail and negative if the transverse ones prevail. For isotropic fluctuations it vanishes, and Ishii’s equation is recovered. Even in this case $\Phi$ differs, in general, from the wall pressure, because the last term of Eq. (34) depends on how the energy of the fluctuations varies with the volume fractions, and not on their direction.

### *3.2 Example: dilute bubbly flow*

To illustrate the magnitude of the new term, consider dilute bubbly flow $(\alpha_2 \ll 1)$ in which the fluctuations are those of the potential flow of the liquid around the bubbles. The fluctuation energy of the liquid is then $1/2\, C_{vm} \rho_1 \alpha_2 u_r^2$, where $C_{vm} = 0.5$ is the virtual mass coefficient of a sphere, and the gas fluctuations are negligible $(\gamma_2 = 0)$. Equating with $1/2\, \rho_1 \alpha_1 \gamma_1 J^2$ gives $\gamma_1 = C_{vm}/(\alpha_1^3\, \alpha_2)$, and, if all the fluctuations are taken as streamwise, the inertial-coupling stress of Eq. (32) results

$$G J^2 = C_{vm} \rho_1 \alpha_2 u_r^2 \tag{35}$$

In the dilute limit, the classical drift stress is $\rho_1\rho_2 J^2/(\alpha_1\alpha_2\rho_m) \approx \rho_2\alpha_2 u_r^2$. The inertial-coupling stress is therefore larger than the drift stress by a factor $C_{vm}\rho_1/\rho_2$, about 400 for air–water flow, independently of $\alpha_2$. This is an upper estimate. In the potential flow around a sphere, 2/5 of the velocity variance corresponds to the streamwise component and 3/10 to each transverse one, so that the coupling stress referred to the wall pressure, Eq. (33), is $GJ^2/10$, about 40 times the drift stress. The stress associated with the multiplier in Eq. (28) is different. It results $\frac{1}{2}C_{vm}\rho_1 u_r^2(4\alpha_2 - 1)$, which tends to $-\rho_1 u_r^2/4$ when $\alpha_2 \to 0$. Its magnitude and sign coincide with the interfacial-pressure correction familiar from potential-flow analyses of dispersed flow (Stuhmiller, 1977; Pauchon and Smereka, 1992), which here emerges directly from the energy of the mixture. This finite value is compensated by the multiplier, because Eq. (31) gives $\Phi - p = \frac{1}{2}C_{vm}\rho_1 u_r^2(1 - 2\alpha_2)$. The sum of both contributions is the momentum flux of the fluctuations, Eq. (35), which vanishes with the volume fraction, as expected.

### *3.3 Body and dissipative forces*

Following the virtual power principle (Taroco et al., 2020), non-conservative forces enter through their virtual work on the admissible displacements, $\iint \sum_i f_i \xi \, dx \, dt$, where $f_i$ is the force per unit volume acting on fluid $i$. For vertical upward flow, gravity contributes $-g\rho_m$, and wall friction contributes the mixture drag $-D_m$. The interfacial drag acts with opposite signs on both fluids and does no work on a common displacement, so it drops out of the mixture balance. In terms of the wall pressure, Eq. (33), the result is

$$\frac{\partial \rho_m v_m}{\partial t} + \frac{\partial}{\partial x}\left[\rho_m v_m^2 + \frac{\rho_1\rho_2}{\alpha_1\alpha_2\rho_m}J^2 + J^2\sum_i \rho_i\alpha_i\left(\gamma_i^x - \gamma_i^y\right) + p_w\right] + g\rho_m + D_m = 0 \tag{36}$$

The equivalent equation in terms of the multiplier, obtained by adding the same forces to Eq. (28), agrees with Clausse and López de Bertodano (2021), where the multiplier $\Phi$ was called pressure.

### *3.4 Constraint reaction and validity of the quasi-equilibrium assumption*

Although the relative motion does not have an equation of its own in the present formulation, the reaction of the constraint can be computed a posteriori. Including the reaction, $\lambda$, in the relative-motion balance of the two-fluid model (Clausse and López de Bertodano, 2021) gives

$$\frac{\partial}{\partial t}(\Gamma J - \Delta\rho\, j) + \frac{\partial}{\partial x}\left(\Gamma j J - \frac{1}{2}\Gamma' J^2\right) - g\Delta\rho + D_J = \lambda \tag{37}$$

where $\Delta\rho = \rho_1 - \rho_2$, $\Gamma = \sum_i \rho_i / \alpha_i + \sum_i \rho_i\, \alpha_i \gamma_i$, $D_J$ is the interfacial drag and the prime denotes the derivative with respect to $\alpha_2$. If the closure is the quasi-equilibrium relation $D_J = g\Delta\rho$, the reaction is the inertia of the relative motion. For constant $j$, using the kinematic wave equation

$$\frac{\partial \alpha_2}{\partial t} + (j + J')\frac{\partial \alpha_2}{\partial x} = 0 \tag{38}$$

gives

$$\lambda = -S(\alpha_2)\, \frac{\partial \alpha_2}{\partial x} \tag{39}$$

where

$$S = \Gamma J'^2 + 2\Gamma' J J' + \frac{1}{2}\Gamma'' J^2 \tag{40}$$

The reaction is physically supplied by a small departure of the drag from the value that strictly balances buoyancy. The drift-flux closure is therefore consistent where

$$\frac{|\lambda|}{g\Delta\rho} = \frac{|S\ \partial\alpha_2 / \partial x|}{g\Delta\rho} \ll 1 \tag{41}$$

which is a local, computable form of the classical requirement that the relative motion relaxes much faster than the mixture evolves. Strict balance of drag and buoyancy $(\lambda = 0)$ holds only for uniform volume fraction or for the particular closures that make the magnitude $S$ vanish identically, which exist only when the two-fluid equations are hyperbolic.

### *3.5 Closures depending on j*

For $J = J(\alpha_2, j)$, as in the Zuber–Findlay (1965) correlation with $C_o \neq 1$, the admissible virtual displacements satisfy $\delta J = (\partial J/\partial j)\delta j$, and the reaction projects onto the mixture balance, which acquires the additional term $(\partial J/\partial j)\lambda$. Since $\lambda$ is small whenever the closure is valid, and the dependence on $j$ is usually weaker than the dependence on $\alpha_2$, this correction is of second order and Eq. (36) remains valid with $J = J(\alpha_2, j)$.

## 4. Drift flux in phase-exchange flows

With mass transfer, the continuity equations become

$$\frac{\partial \alpha_i}{\partial t} + \frac{\partial \alpha_i u_i}{\partial x} = (-1)^i \frac{\Gamma_q}{\rho_i} \tag{42}$$

$$\frac{\partial j}{\partial x} = \frac{\Gamma_q \, \Delta\rho}{\rho_1 \rho_2} \tag{43}$$

where $\Gamma_q$ is the phase-change rate.

When the continuity equations are imposed through Lagrange multipliers (Lin, 1963), the mass created in each fluid carries the conjugate momentum per unit mass of that fluid, $\tilde{u}_i = \pi_i/(\rho_i \alpha_i)$, and the mixture balance acquires the source $\Gamma_q(\tilde{u}_2 - \tilde{u}_1)$. The momentum flux, Eq. (24), is unchanged. From Eq. (18), we can write

$$\tilde{u}_2 - \tilde{u}_1 = u_r \, (1 + \kappa) \tag{44}$$

where

$$\kappa = \frac{\alpha_1 \alpha_2 \, \rho_m}{\rho_1 \rho_2} \, G \tag{45}$$

Unlike the adiabatic case, the transferred mass changes its velocity, which requires an interfacial momentum exchange. Assigning to this exchange a total force partitioned in both phases:

$$f_1 + f_2 = -\Gamma_q(\tilde{u}_2 - \tilde{u}_1) \tag{46}$$

the source is canceled in the mixture balance equation, which recovers the conservative form of Eq. (36). This force represents the momentum change of the transferred mass, including the momentum of the fluctuation structures attached to it. Without inertial coupling $(\kappa = 0)$, it reduces to the familiar $\Gamma_q u_r$.

The distribution of this force between fluids does not affect the mixture balance, but it determines the dissipation of mechanical energy. Writing $f_1 = -\theta\Gamma_q(\tilde{u}_2 - \tilde{u}_1)$ and $f_2 = -(1 - \theta)\Gamma_q(\tilde{u}_2 - \tilde{u}_1)$, the kinetic energy balance gives the dissipation rate

$$\mathcal{D} = \Gamma_q \, u_r^2 \left[ (1 + \kappa)(\alpha_1 - \theta) + \frac{1}{2}(\alpha_2 - \alpha_1) + \frac{1}{2}\alpha_1^2 \alpha_2^2 \left( \frac{\partial \alpha_2 \gamma_2}{\partial \alpha_2} - \frac{\partial \alpha_1 \gamma_1}{\partial \alpha_1} \right) \right] \tag{47}$$

Without inertial coupling, Eq. (47) reduces to $\mathcal{D} = \Gamma_q \, u_r^2 (1/2 - \theta)$. Since $\kappa \geq 0$, the dissipation is a decreasing function of $\theta$ for evaporation, and the second law requires $\theta \leq \theta_{rev}$, where $\theta_{rev}$ is the value for which $\mathcal{D} = 0$. Assigning the whole force to the vapor $(\theta = 0)$ gives the maximum admissible dissipation, the analog of a perfectly inelastic collision in which the new vapor is born with the liquid velocity and is then accelerated by the vapor stream. For strongly coupled flow $(\kappa \gg 1)$, $\theta_{rev} \approx \alpha_1$, so that the vapor-side assignment is always dissipative.

## 5. Conclusions

The drift-flux mixture momentum equation with inertial coupling can be derived from Hamilton’s principle in a few lines, without Clebsch potentials, by treating the algebraic drift-flux closure as a nonholonomic constraint. D’Alembert’s principle restricts the virtual displacements to common translations of both phases. Since a uniform common translation is a symmetry of the Lagrangian compatible with the constraint, the nonholonomic Noether theorem gives the mixture momentum equation directly as the corresponding conserved current, whereas the relative momentum, associated with a non-admissible translation, is balanced by the reaction of the constraint. The only physical input beyond the classical model is the fluctuation kinetic energy induced by the relative motion. This energy carries no net momentum because it is Galilean invariant (Appendix C), but its dependence on the volume fractions generates a stress, in the same way that the dependence of internal energy on density generates pressure. The multiplier that enforces the confinement condition is not the wall pressure, because it takes up part of the stress originated by the fluctuations. The comparison with the momentum balance gives the relation between them, Eq. (31), and leads to the momentum equation in terms of the wall pressure, Eq. (32), where the inertial-coupling stress is the momentum flux of the velocity fluctuations, $J^2 \sum_i \rho_i \alpha_i \gamma_i$. This stress is positive if the fluctuations are mainly streamwise. In general, the momentum flux of the transverse fluctuations must be subtracted, Eq. (33), so that the coupling stress vanishes for isotropic fluctuations. For dilute bubbly flow, the inertial-coupling stress dominates the drift stress of Ishii’s model, whereas the stress associated with the multiplier reduces to the classical potential-flow interfacial pressure. The reaction of the drift-flux constraint provides a local criterion for the validity of the quasi-equilibrium assumption, and the formulation extends naturally to evaporating flows, where the momentum exchange of the transferred mass must be based on the conjugate velocities of the phases.

The Noether theorem explains why forcing a drift-flux constitutive relation $J(\alpha_2)$ precludes a conservation law for the relative motion. A translation of the phases in opposite directions changes $J$, so its generator violates the constraint and condition (ii) fails. The corresponding relative momentum, $M_J$, then satisfies a balance equation containing the reaction of the constraint (Eq. (37)). Likewise, a Galilean boost that adds the same velocity to both phases leaves $u_r$ and $J$ unchanged; it is therefore an admissible symmetry, and it yields the motion of the center of mass of the mixture with velocity $v_m = P/\rho_m$.

There is a symmetry break that is worth mentioning. Notice that the kinetic energy is quadratic in the velocities, so the conservative two-fluid dynamics is invariant under time reversal, $t \to -t$, $u_i \to -u_i$. On the contrary, the drift-flux closure is not, because time reversal changes the sign of $J$ but not of $J(\alpha_2)$. Therefore, the drift-flux closure breaks time-reversal symmetry because it is affine in the velocities. In this precise sense, the algebraic closure already carries the irreversibility of the interfacial drag, even before the drag force is introduced explicitly through the virtual power.

# Appendix A. Preservation of continuity by the variations

In Clausse and López de Bertodano (2021), the continuity equations entered the Lagrangian as restrictions with Lagrange multipliers, which became the Clebsch potentials $\varphi_i$ of the velocity fields. In the present formulation no multipliers are needed for continuity, because the variations themselves are constructed so that continuity is satisfied identically. Each variation is generated by a virtual displacement $\xi_i(x,t)$ of the particles of fluid *i*, and the corresponding changes of volume fraction and velocity are those induced by moving the particles while keeping their volume fixed:

$$\delta\alpha_i = -\frac{\partial(\alpha_i \xi_i)}{\partial x}, \qquad \delta u_i = \frac{\partial \xi_i}{\partial t} + u_i \frac{\partial \xi_i}{\partial x} - \xi_i \frac{\partial u_i}{\partial x} \tag{A1}$$

which reduce to Eqs. (B1)–(B2) when $\xi_1 = \xi_2 = \xi$. Combining these expressions and using the continuity equation of the unperturbed flow, Eq. (6), the variation of the volumetric flux of each fluid takes the simple form

$$\delta(\alpha_i u_i) = \alpha_i \, \delta u_i + u_i \, \delta\alpha_i = \frac{\partial(\alpha_i \xi_i)}{\partial t} \tag{A2}$$

so that the linearized continuity equation is satisfied for any displacement field,

$$\frac{\partial \, \delta\alpha_i}{\partial t} + \frac{\partial \, \delta(\alpha_i u_i)}{\partial x} = -\frac{\partial^2(\alpha_i \xi_i)}{\partial t \, \partial x} + \frac{\partial^2(\alpha_i \xi_i)}{\partial x \, \partial t} = 0 \tag{A3}$$

The varied fields therefore always describe a flow that conserves the volume of each fluid, and the continuity constraints need not be enforced separately. This is possible because, in the Lagrangian description, continuity is a holonomic constraint: the volume fraction of each fluid is determined by the deformation of its particle map. For holonomic constraints, restricting the variations and introducing Lagrange multipliers are equivalent, and indeed the multipliers of previous formulations are recovered as $\partial\varphi_i / \partial x = \pi_i / \alpha_i$, the conjugate momentum per unit volume of each fluid. The equivalence fails for nonholonomic constraints, such as the drift-flux closure, which is why that constraint is imposed in the present formulation through d’Alembert’s principle rather than through a multiplier.

The confinement condition, $\alpha_1 + \alpha_2 = 1$, is not preserved by the variations. For a common displacement,

$$\delta(\alpha_1 + \alpha_2) = -\frac{\partial \xi}{\partial x} \tag{A4}$$

which vanishes only for uniform displacements. This holonomic constraint, which is algebraic in the volume fractions, must therefore be imposed by a multiplier, $\Phi$, which enters the stress through the term $-\sum \alpha \, \partial\mathcal{L}/\partial\alpha$ of Eq. (17). Finally, with phase change the continuity equations acquire the sources $s_i = (-1)^i \Gamma_q/\rho_i$, and the variations can no longer be generated by displacements of particles of fixed volume. In that case the continuity equations must be imposed through Lagrange multipliers (Lin, 1963), which is the procedure followed in Section 4.

## Appendix B. Direct proof of the momentum current

Let the translation of Section 3 depend on position and time, $\varepsilon \rightarrow \xi(x, t)$, with $\xi$ vanishing at the boundaries of the domain. Since $\xi$ is common to both phases, the variation remains admissible. The induced Eulerian variations are

$$\delta u_i = \frac{\partial \xi}{\partial t} + u_i \frac{\partial \xi}{\partial x} - \xi \frac{\partial u_i}{\partial x} \tag{B1}$$

$$\delta \alpha_i = -\frac{\partial (\alpha_i \xi)}{\partial x} \tag{B2}$$

which preserve the volume of each fluid element and reduce to Eq. (14) for constant $\xi = \varepsilon$. Denoting by $\pi_i = \partial\mathcal{L}/\partial u_i$ the momentum density conjugated to each velocity, the variation of the action is

$$\delta \iint \mathcal{L} \, dx \, dt = \iint \sum_i \left( \pi_i \, \delta u_i + \frac{\partial \mathcal{L}}{\partial \alpha_i} \, \delta \alpha_i \right) dx \, dt \tag{B3}$$

Substituting Eqs. (B1)–(B2) and integrating by parts gives

$$\iint \xi \left[ -\frac{\partial}{\partial t} \sum_i \pi_i - \frac{\partial}{\partial x} \sum_i u_i \, \pi_i - \sum_i \pi_i \frac{\partial u_i}{\partial x} + \sum_i \alpha_i \frac{\partial}{\partial x} \left( \frac{\partial \mathcal{L}}{\partial \alpha_i} \right) \right] dx \, dt = 0 \tag{B4}$$

Since $\mathcal{L}$ does not depend explicitly on $x$, the chain rule gives

$$\partial \mathcal{L} / \partial x = \sum_i \left( \pi_i \frac{\partial u_i}{\partial x} + \frac{\partial \mathcal{L}}{\partial \alpha_i} \frac{\partial \alpha_i}{\partial x} \right) \tag{B5}$$

Combining Eqs. (B4) and (B5) and regarding that $\xi$ is arbitrary yields Eqs. (15)–(17). This construction, in which the parameter of a global symmetry is made local, is the standard proof of Noether’s theorem.

## Appendix C. Galilean invariance and the momentum density

The fact that the inertial coupling does not contribute to the mixture momentum density is not a coincidence of the algebra, but a consequence of Galilean invariance. A boost that adds the same constant velocity $c$ to both fluids, $u_i \rightarrow u_i + c$, leaves the relative velocity, the drift flux and the fluctuation energy unchanged, and therefore it is a symmetry of the Lagrangian that respects the drift-flux constraint. The corresponding Noether law is the center-of-mass theorem, which requires the momentum density to coincide with the mass flux,

$$P = \sum_i \frac{\partial \mathcal{L}}{\partial u_i} = \sum_i \rho_i \, \alpha_i u_i = \rho_m v_m \tag{C1}$$

Any model of inertial coupling in which the fluctuation energy depended on the absolute velocities, and thus contributed to the momentum density of the mixture, would violate Galilean invariance. The inertial coupling does modify the conjugate momentum of each fluid, Eq. (18), but only by equal and opposite amounts, which cancel in the mixture.

# References

Arnold, V. I., Kozlov, V. V., and Neishtadt, A. I., *Mathematical Aspects of Classical and Celestial Mechanics*, Encyclopaedia of Mathematical Sciences Vol. 3 (Springer, Berlin, 1988).

Bloch, A. M., *Nonholonomic Mechanics and Control* (Springer, New York, 2003).

Bloch, A. M., Krishnaprasad, P. S., Marsden, J. E., and Murray, R. M., “Nonholonomic mechanical systems with symmetry,” Arch. Ration. Mech. Anal. **136**, 21–99 (1996).

Casetta, L., and Pesce, C. P., “On Seliger and Whitham’s variational principle for hydrodynamic systems from the point of view of ‘fictitious particles’,” Acta Mech. **219**, 181–184 (2011).

Clausse, A., and López de Bertodano, M., “Natural modes of the two-fluid model of two-phase flow,” Phys. Fluids **33**, 033324 (2021).

Clausse, A., Chetty, K., Buchanan, J., Ram, R., and López de Bertodano, M., “Kinematic stability and simulations of the variational two-fluid model for slug flow,” Phys. Fluids **34**, 043301 (2022).

Farkhutdinov, T., Gay-Balmaz, F., and Putkaradze, V., “Geometric variational approach to the dynamics of porous medium, filled with incompressible fluid,” Acta Mech. **231**, 3897–3924 (2020).

Franceschini, L., Pesce, C. P., and Franzini, G. R., “The mechanics of variable mass systems applied to the added mass concept of a moving cylinder in water,” Acta Mech. (2025), doi:10.1007/s00707-025-04402-w.

Gavrilyuk, S. L., and Perepechko, Yu. V., “Variational approach to constructing hyperbolic models of two-velocity media,” J. Appl. Mech. Tech. Phys. **39**, 684–698 (1998).

Gavrilyuk, S. L., and Teshukov, V. M., “Drag force acting on a bubble in a cloud of compressible spherical bubbles at large Reynolds numbers,” Eur. J. Mech. B/Fluids **24**, 468–477 (2005).

Gavrilyuk, S. L., Gouin, H., and Perepechko, Yu. V., “Hyperbolic models of homogeneous two-fluid mixtures,” Meccanica **33**, 161–175 (1998).

Gavrilyuk, S. L., Gouin, H., and Teshukov, V. M., “Bubble effect on Kelvin–Helmholtz instability,” Continuum Mech. Thermodyn. **16**, 31–42 (2004).

Gavrilyuk, S., and Gouin, H., “A new form of governing equations of fluids arising from Hamilton’s principle,” Int. J. Eng. Sci. **37**, 1495–1520 (1999).

Geurst, J. A., “Variational principles and two-fluid hydrodynamics of bubbly liquid/gas mixtures,” Physica A **135**, 455–486 (1986).

Giovine, P., and Oliveri, F., “Wave features related to a model of compressible immiscible mixtures of two perfect fluids,” Acta Mech. **96**, 85–96 (1993).

Gouin, H., “Variational theory of mixtures in continuum mechanics,” Eur. J. Mech. B/Fluids **9**, 469–491 (1990).

Holm, D. D., Marsden, J. E., and Ratiu, T. S., “The Euler–Poincaré equations and semidirect products with applications to continuum theories,” Adv. Math. **137**, 1–81 (1998).

Ishii, M., *Thermo-Fluid Dynamic Theory of Two-Phase Flow* (Eyrolles, Paris, 1975).

Ishii, M., and Hibiki, T., *Thermo-Fluid Dynamics of Two-Phase Flow* (Springer, New York, 2011).

Lhuillier, D., Chang, C.-H., and Theofanous, T. G., “On the quest for a hyperbolic effective-field model of disperse flows,” J. Fluid Mech. **731**, 184–194 (2013).

Lin, C. C., “Hydrodynamics of helium II,” in *Proceedings of the International School of Physics “Enrico Fermi”, Course XXI: Liquid Helium*, edited by G. Careri (Academic Press, New York, 1963), pp. 93–146.

López de Bertodano, M., Fullmer, W., Clausse, A., and Ransom, V. H., *Two-Fluid Model Stability, Simulation and Chaos* (Springer, Cham, 2017).

Noether, E., “Invariante Variationsprobleme,” Nachr. Ges. Wiss. Göttingen, Math.-Phys. Kl. **1918**, 235–257 (1918); English translation by M. A. Tavel, Transport Theory Stat. Phys. **1**, 186–207 (1971).

Pauchon, C., and Smereka, P., “Momentum interactions in dispersed flow: An averaging and a variational approach,” Int. J. Multiphase Flow **18**, 65–87 (1992).

Seliger, R. L., and Whitham, G. B., “Variational principles in continuum mechanics,” Proc. R. Soc. Lond. A **305**, 1–25 (1968).

Stuhmiller, J. H., “The influence of interfacial pressure forces on the character of two-phase flow model equations,” Int. J. Multiphase Flow **3**, 551–560 (1977).

Taroco, E. O., Blanco, P. J., and Feijóo, R. A., *Introduction to the Variational Formulation in Mechanics: Fundamentals and Applications* (John Wiley & Sons, 2020).

Wallis, G. B., “Inertial coupling in two-phase flow: Macroscopic properties of suspensions in an inviscid fluid,” Multiphase Sci. Technol. **5**, 239–361 (1990).

Zuber, N., and Findlay, J. A., “Average volumetric concentration in two-phase flow systems,” J. Heat Transfer **87**, 453–468 (1965).